\documentclass[twocolumn,preprintnumbers,superscriptaddress,longbibliography,floatfix]{revtex4-2}

\usepackage{xcolor}
\usepackage{graphicx}
\usepackage{tikz}
\usetikzlibrary{positioning,fit,arrows.meta}
\graphicspath{{figures/}}
\usepackage{xspace}
\usepackage[colorlinks=true,citecolor=persianblue,linkcolor=persianblue,urlcolor=persianblue]{hyperref}
\usepackage{xurl}  % break long URLs in the bibliography

\definecolor{persianblue}{rgb}{0.11, 0.22, 0.73}

\newcommand{\Qibo}{\texttt{Qibo}\xspace}
\newcommand{\Qibolab}{\texttt{Qibolab}\xspace}
\newcommand{\Qibocal}{\texttt{Qibocal}\xspace}
\newcommand{\QMCP}{\texttt{qibocal-mcp}\xspace}
\newcommand{\tool}[1]{\texttt{#1}}

\begin{document}

\preprint{TIF-UNIMI-2026-20}

\title{\QMCP: connecting LLM agents to an open-source calibration framework for superconducting qubits}

\newcommand{\MIaff}{TIF Lab, Dipartimento di Fisica, Universit\`a degli Studi di Milano, Milan, Italy.}
\newcommand{\INFNUNIMI}{INFN, Sezione di Milano, I-20133 Milan, Italy.}
\newcommand{\TII}{Quantum Research Center, Technology Innovation Institute, Abu Dhabi, UAE.}
\newcommand{\CERNaff}{CERN, Theoretical Physics Department, CH-1211 Geneva 23, Switzerland.}

\author{Lorenzo Ballerio}
\affiliation{\TII}

\author{Alessandro Candido}
\affiliation{\TII}

\author{Stefano Carrazza}
\affiliation{\TII}
% \affiliation{\CERNaff}
\affiliation{\MIaff}
\affiliation{\INFNUNIMI}

\author{Roy Stegeman}
\affiliation{\TII}

\begin{abstract}
  Calibrating superconducting qubits depends on expert judgment, for example to
  read noisy plots, spot anomalies, and choose scan windows. We present \QMCP, an
  open-source Model Context Protocol server that exposes the \Qibocal calibration
  framework to large language model (LLM) agents through a structured, auditable
  interface. Its session model keeps trial runs separate from platform updates and saves
  accepted states as versions on a git branch for review. We report three case studies
  on a five-qubit chip. A supervised full-chip recalibration ended with errors per
  Clifford close to $10^{-3}$ on all qubits and a CZ gate on all four pairs, the agent
  traced an apparent defect to the leaking drive local oscillator of a neighboring qubit,
  and it tracked the flux arcs of all five qubits. The corrections of the operator were
  concentrated at the start of a task and decreased once a procedure was
  established and repeated.
\end{abstract}

\maketitle

% =============================================================================
\section{Introduction}
\label{sec:intro}

Superconducting qubits need regular calibration because their parameters drift~\cite{Klimov:2018drift}, and each
recalibration chains many dependent experiments, from spectroscopy of resonators and
qubits through Rabi and Ramsey measurements to readout optimization and gate tuning,
each of which builds on earlier results. Calibration graphs~\cite{Kelly:2018gey}
organize these experiments into dependent steps with explicit success criteria, and
calibration frameworks provide the experiments as libraries of protocols. Examples are
\Qibocal~\cite{Pasquale:2024dkm,qibocal_zenodo}, LabOne Q with its applications
library~\cite{zi_laboneq}, and QUAlibrate~\cite{qm2025qualibrate}. This
automation handles routine steps well, but some steps still require someone to read a
noisy plot, recognize an anomaly, choose a scan window, or decide what to try next, so
bringing up a new chip and keeping it operational still take considerable expert time.
Reinforcement learning, one of several machine-learning approaches to quantum control
and calibration~\cite{Alexeev:2024dqv}, optimizes well-defined objectives on real
hardware~\cite{Baum:2021rl,Sivak:2026rlqec}, but these open-ended decisions have no such
objective.

Agents built on large language models (LLMs)~\cite{Brown:2020fewshot}, which interleave
reasoning or text generation with calls to external
tools~\cite{Yao:2023react,Schick:2023toolformer}, can take on some of these decisions,
and several groups have used agents to calibrate superconducting qubits on real
hardware. Some of these agents write code against instrument
interfaces~\cite{Li:2026ydy} or against a lab's own control
software~\cite{Cao:2025kagents}, while others call skills distilled from expert practice
that wrap a group's existing scripts as parameterized commands with acceptance criteria
and audit records~\cite{Xu:2026vibe}. In another case an agent took the role of the user of a
group's in-house orchestration software, which runs and fits the measurements, working from
a Jupyter notebook~\cite{Yankelevich:2026case}. In this way agents have calibrated for three hours
without intervention~\cite{Cao:2025kagents} and have handled a processor with more than
one hundred qubits~\cite{Xu:2026vibe}. Related work includes a benchmark of vision-language
models for reading calibration plots, together with an open fine-tuned model~\cite{Cao:2026qcaleval}, and an open agent
blueprint~\cite{nvidia2026qcablueprint}. Agents have also run transport measurements on
quantum devices, assessed against an expert in a blinded trial~\cite{Gomez:2026hera},
and calibrated a simulated transmon chip from its measurement
plots~\cite{Tripathy:2026byg}. The Model Context Protocol (MCP)~\cite{mcp} is an open
standard for connecting agents to external tools, and MCP servers already give agents access to laboratory
instruments~\cite{Cai:2026instrmcp,instrmcp}, circuit execution~\cite{Shiraishi:2026mcp},
and the documentation and code of the \Qibo
framework~\cite{Efthymiou:2020bpl,Esposito:2026wcv}. On a trapped-ion platform, an agent
has built a calibration stack through MCP tools behind a safety filter that passes each call
only with an authorization token, issued after a simulated check or by an
operator~\cite{Wang:2026cyt}.

In this work we present \QMCP, an open-source MCP server that gives agents access to
\Qibocal by exposing its protocol library
and platform state, so that the same calibration framework can be operated through
scripts or by an agent. A practical benefit of building on MCP is that \QMCP works
with any MCP-compatible client and model. Beyond access to the protocols, \QMCP
contributes a session model that keeps trial runs separate from platform updates, since
runs never change the platform and the agent applies an update only through a separate
call. Its instructions permit that call only after the evidence has been inspected, and
saving the resulting state as a version on a git branch, reviewed as a pull request, only
after the diff has been confirmed, although the server enforces neither condition
(Sec.~\ref{sec:session}).

We demonstrate \QMCP in three case studies, a supervised full-chip recalibration, the
diagnosis of a local-oscillator artifact, and the tracking of qubit flux arcs, all on a
five-qubit chip with Qblox electronics. Since they are demonstrations rather than
benchmarks, for each we report the outcome together with the errors of the agent and the
corrections of the operator. The server, its session model, and these case studies are
the contributions of this work.

Section~\ref{sec:architecture} describes the architecture of
\QMCP and Sec.~\ref{sec:cases} the case studies, while Sec.~\ref{sec:discussion}
discusses what they show, their limitations, and the outlook. Appendix~\ref{app:setup} describes the
experimental setup, App.~\ref{app:lo} gives further details of the local-oscillator diagnosis, and App.~\ref{app:gates} reports a
second task of the same kind as the flux-arc tracking, the calibration of single-qubit gates along the flux arc.

% =============================================================================
\section{Architecture}
\label{sec:architecture}

\begin{figure*}[tbp]
  \centering
  \begin{tikzpicture}[
      font=\footnotesize, node distance=3mm and 6mm,
      box/.style={draw, rounded corners=2pt, align=center, minimum height=7mm,
                  inner sep=3pt, fill=white},
      host/.style={draw, dashed, rounded corners=3pt, inner sep=5pt, gray},
      hostlabel/.style={font=\scriptsize\itshape, gray, anchor=north west},
      arr/.style={-{Stealth[length=2mm]}, thick},
      lab/.style={font=\scriptsize, midway, fill=white, inner sep=1pt}]
    % ---------------------------------------------------------------- (a)
    \node[box, minimum width=30mm] (client) {MCP client\\ and LLM};
    \node[box, minimum width=30mm, below=6mm of client] (agent) {\texttt{qibocal-agent}\\
      launch, environments};
    \node[box, minimum width=30mm, below=7mm of agent] (server) {\texttt{qibocal-mcp}\\
      tools, context, policy};
    \node[box, minimum width=30mm, below=of server] (qibocal) {\Qibocal executor\\
      protocols, fits, reports};
    \node[box, minimum width=30mm, below=of qibocal] (qibolab) {\Qibolab platform};
    \node[box, minimum width=30mm, below=of qibolab] (instr) {instruments};
    \draw[arr, <->] (client) -- node[lab] {stdio} (agent);
    \draw[arr, <->] (agent) -- node[lab] {stdio, local or SSH} (server);
    \draw[arr] (server) -- (qibocal);
    \draw[arr] (qibocal) -- (qibolab);
    \draw[arr] (qibolab) -- (instr);
    \node[font=\bfseries, anchor=south west] at ([xshift=-6mm]client.north west) {(a)};
    % ---------------------------------------------------------------- (b)
    \begin{scope}[xshift=46mm, yshift=-6mm]
      \node[box, minimum width=24mm] (laptop) at (0,0) {client and LLM\\ \texttt{qibocal-agent}};
      \node[box, minimum width=27mm] (gateway) at (40mm,0) {gateway\\ \texttt{qibocal-mcp}};
      \node[box, minimum width=27mm] (local) at (40mm,-17mm) {worker\\ inspection, updates};
      \node[box, minimum width=27mm] (store) at (40mm,-34mm) {shared storage\\ reports, snapshots};
      \node[box, minimum width=22mm] (worker) at (80mm,-17mm) {worker\\ acquisition};
      \node[box, minimum width=22mm] (hw) at (80mm,-34mm) {instruments};
      \draw[arr, <->] (laptop) -- node[lab, above=1pt, fill=none] {stdio, SSH} (gateway);
      \draw[arr] (gateway) -- node[lab, right=1pt, fill=none] {per operation} (local);
      \draw[arr] (gateway.east) -| node[lab, above=1pt, pos=0.3, fill=none] {\texttt{srun}, acquisitions} (worker.north);
      \draw[arr] (worker) -- (hw);
      \draw[arr, <->] (local) -- (store);
      \draw[arr, <->] (worker.south west) -- (store.east);
      \node[host, fit=(gateway) (local) (store)] (access) {};
      \node[hostlabel, anchor=south west] at (access.north west) {access node};
      \node[host, fit=(worker) (hw)] (compute) {};
      \node[hostlabel, anchor=north west] at (compute.south west) {compute node};
      \node[font=\scriptsize, gray, below=2mm of laptop, align=center] {model traffic\\ stays here};
      \node[font=\bfseries, anchor=south west] at ([xshift=-4mm,yshift=5mm]laptop.north west) {(b)};
    \end{scope}
  \end{tikzpicture}
  \caption{(a) Components of \QMCP. The client runs the LLM and talks MCP over stdio to
    \texttt{qibocal-agent}, which starts the \texttt{qibocal-mcp} server locally or over
    SSH. The server drives \Qibocal, which runs the protocols on the \Qibolab platform.
    (b) Queued deployment on a cluster. The gateway on the access node holds no
    allocation, starts a fresh worker for every operation, and submits only acquisitions
    as SLURM jobs on the compute node connected to the instruments. All workers share the
    session report and the accepted state through shared storage.}
  \label{fig:overview}
\end{figure*}
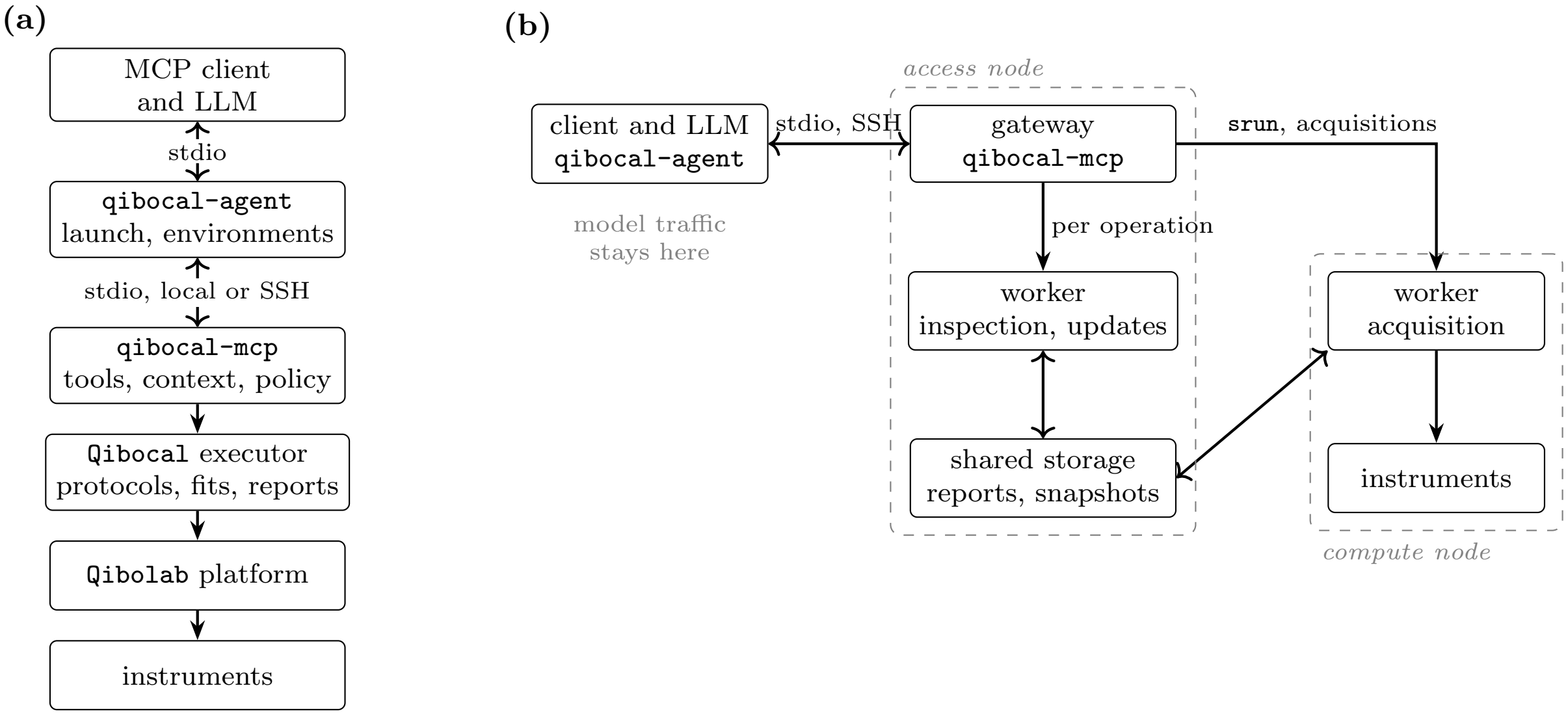

\QMCP consists of two packages (Fig.~\ref{fig:overview}a). The server,
\texttt{qibocal-mcp}, wraps the executor of \Qibocal with automatic platform updates
switched off, so that it acquires data, fits it, and writes a report, and it exposes these
operations as MCP tools to a client in which the LLM runs. The server makes no model calls
and leaves the calibration strategy to the model, since it prescribes no sequence of
protocols, no acceptance threshold for fits, and no workflow engine. What it supplies
instead is the context of the platform, the protocol library of \Qibocal and a
calibration policy, which tells the agent how to plan, how to inspect results, and when
it may update the platform. The orchestration package, \texttt{qibocal-agent}, launches
the server locally or on a remote host, provisions its Python environment, stores named
configurations, and serves the \Qibocal reports to the operator's browser. It also
provides an autonomous mode, in which an agent built on the same server and policy
pursues an objective without a chat, a mode that we did not use in this work.

An agent can do nothing through MCP that it could not do through
direct function calling, so the choice of MCP is an engineering one. Because the
protocol is open, the same MCP server works with any MCP client and any model, open
models included, and every acquisition of the agent passes through one logged
interface, whose tools operators can allow or deny in their MCP client
(Sec.~\ref{sec:session}). Whether a curated library of protocols serves the agent
better than code it generates itself is discussed in Sec.~\ref{sec:discussion}.

% -----------------------------------------------------------------------------
\subsection{Interface}
\label{sec:interface}

The server exposes the tools of Table~\ref{tab:tools}, a context resource, and the
calibration policy as an MCP prompt. Discovery gives the agent a compact JSON context,
which lists the qubits, each protocol with a summary and its parameter
names, and the syntax of sweep ranges, while \tool{get\_protocol} returns the full
definition of one protocol, with types and units, on request. The context is kept small
because the agent reads it at every discovery and it occupies the model's context window.
The policy is also registered as the tool \tool{calibrate} for clients that ignore
prompts, so that every integration follows the same instructions, defined by the server.

Execution goes through a single tool, \tool{execute\_protocol}, which binds any built-in
\Qibocal protocol to its parameters and targets, so the interface does not grow with the
protocol library. The same call accepts per-run overrides of platform parameters, which
apply to a copy of the platform for that run only, and this is how the agent moved local oscillators (LOs)
and probe frequencies in Sec.~\ref{sec:cases} without changing the stored platform.
Acquisitions run in the background, one at a time, and \tool{execute\_protocol} returns
within a configurable wait, with either the result or a handle and the progress, so that
request timeouts of the client never interrupt a run, which \tool{get\_run} then follows
and \tool{cancel\_run} stops.

Results return as tables of fitted values and as the images of the \Qibocal report, which
are the agent's primary evidence. Each image shows the data alone and is preceded by a
text giving its axes, ranges, and traces, so the model must be able to inspect images,
while the decorated figures with fits are available on request. Large results, such as
single shots, are returned only when the agent asks for them by name, and an interactive
view of the same plots serves the operator in clients that support it. The remaining
tools change and record the platform state (Sec.~\ref{sec:session}).

% -----------------------------------------------------------------------------
\subsection{Session model and oversight}
\label{sec:session}

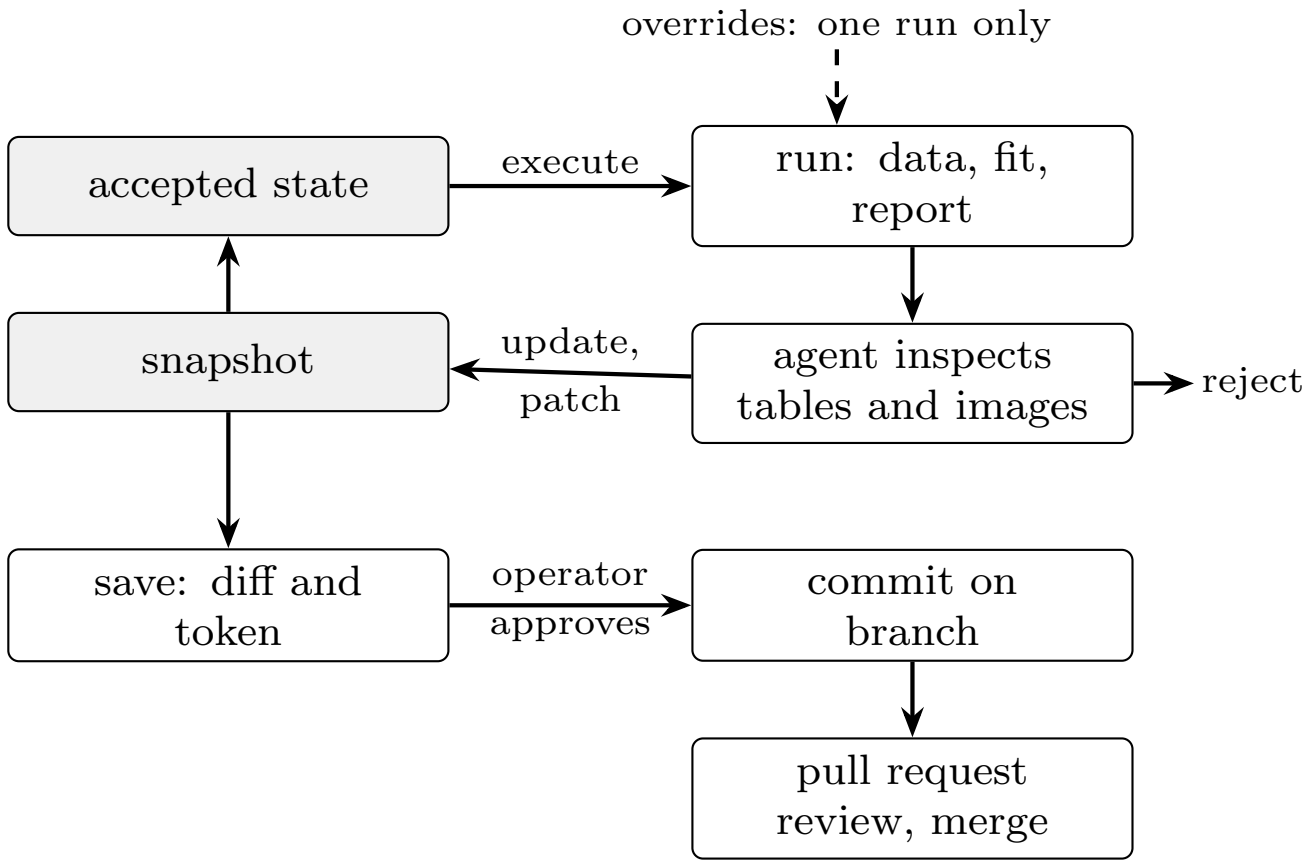
\begin{figure}[tbp]
  \centering
  \begin{tikzpicture}[
      font=\footnotesize, node distance=5mm and 4mm,
      box/.style={draw, rounded corners=2pt, align=center, minimum height=6.5mm,
                  inner sep=3pt, fill=white, text width=27mm},
      st/.style={box, fill=gray!12},
      arr/.style={-{Stealth[length=2mm]}, thick},
      lab/.style={font=\scriptsize, fill=white, inner sep=1pt}]
    \node[st] (state) {accepted state};
    \node[box, right=16mm of state] (run) {run: data, fit,\\ report};
    \node[box, below=of run] (inspect) {agent inspects\\ tables and images};
    \node[st, below=of state] (snap) {snapshot};
    \node[box, below=9mm of snap] (diff) {save: diff and\\ token};
    \node[box, right=16mm of diff] (commit) {commit on\\ branch};
    \node[box, below=of commit] (pr) {pull request\\ review, merge};
    \draw[arr] (state) -- node[lab, above=1pt, fill=none] {execute} (run);
    \draw[arr, dashed] ([yshift=2mm]run.north) ++(-5mm,3mm) node[lab, above] {overrides: one run only} -- ([xshift=-5mm]run.north);
    \draw[arr] (run) -- (inspect);
    \draw[arr] (inspect) -- node[lab, above=1pt, fill=none] {update,} node[lab, below=1pt, fill=none] {patch} (snap);
    \draw[arr] (snap) -- (state);
    \draw[arr] (inspect.east) -- ++(4mm,0) node[lab, right] {reject};
    \draw[arr] (snap) -- (diff);
    \draw[arr] (diff) -- node[lab, above=1pt, fill=none] {operator} node[lab, below=1pt, fill=none] {approves} (commit);
    \draw[arr] (commit) -- (pr);
  \end{tikzpicture}
  \caption{Session model. Runs start from the accepted state and never change it, and
    per-run overrides apply to one run only. After inspection, the agent either rejects
    a result or accepts it as an update or patch, which is saved as a snapshot and
    becomes the new accepted state. Accepted states become versions only through a
    two-step save, approved by the operator, and versions are reviewed as pull requests.}
  \label{fig:session}
\end{figure}

Each session keeps a \Qibocal report, which collects its runs, its notes, and a snapshot of every platform update, together with an
accepted state from which every acquisition starts
(Fig.~\ref{fig:session}). A run never changes this state. The agent changes it only by
applying the fit of a completed run with \tool{update\_platform} or by editing single
values with \tool{patch\_platform}, and every platform update is saved as an immutable
snapshot that later runs restore. Notes, appended for the session and for each run,
record the agent's plans and the findings it inspected, so that the report can be read
later without the chat. A new session can start from the current state, a past run, a
snapshot, or any saved version, and it gets a fresh report while earlier ones stay
untouched.

Accepted states are written to the platform's files only when they are saved as a
version, which is a commit in the git repository that holds the platform. The agent saves a version in two
calls, the first returning the differences from the branch together with a confirmation
token that ties the second call to exactly those differences, and the second committing once the operator has approved them. A calibration
procedure extends one branch across sessions, and the branch is reviewed as a pull request
in the same way as a calibration made by hand, as for the recalibration of
Sec.~\ref{sec:case-recal}. Figure~\ref{fig:session} summarizes this flow, from runs on the accepted state through inspection and acceptance to a saved version under review. Each commit names the session whose runs, reports, and notes
produced it, in the spirit of keeping research data and its provenance findable and
reusable~\cite{Wilkinson:2016fair}.

Both safeguards of the session model rely on the agent following its instructions. The
agent is told to update the platform only when the evidence it has inspected justifies the
change, and the server does not check whether it did. Likewise, the agent is told to
complete a save only after the operator has approved the changes, but because the agent
itself receives the confirmation token, the server cannot verify that the approval came
from the operator. Before any
acquisition, the instructions also ask the agent to obtain an objective, approved
hardware limits, a budget, and stopping criteria from the operator, which keeps a human in
charge of what reaches the device, but \QMCP does not enforce these limits either. Unlike
the MCP-based system of Ref.~\cite{Wang:2026cyt}, whose safety filter lets a call reach the hardware only after
a simulated check against per-device bounds or with an operator's token, \QMCP is not a
safety layer, and the operator remains responsible for hardware limits and budgets.

% -----------------------------------------------------------------------------
\subsection{Deployment}
\label{sec:deployment}

The client launches \texttt{qibocal-agent} as an ordinary stdio subprocess, which in turn
starts the server either locally or on a remote host through SSH, so that MCP messages,
report images included, travel over that stream without any HTTP service, open port, or
tunnel (Fig.~\ref{fig:overview}b). The model's traffic stays on the client machine, so
model credentials never reach the cluster, while the server reaches the instruments
through the connections configured in the \Qibolab~\cite{Efthymiou:2023att,qibolab_zenodo} platform. Given a SLURM partition, the
server runs as a gateway on the access node, which holds no allocation and starts a fresh
worker for every operation. Only acquisitions need the instruments, so only they
are submitted as SLURM jobs. Every other operation, such as inspecting or updating the
platform state, runs in a worker on the access node without waiting for an allocation,
and all workers share the session report and the latest accepted state through shared
storage.

We submit each acquisition as its own SLURM job because the chip is shared with other
users through the queue. An agent spends most of a session reading results and reasoning,
and in our case studies the hardware was busy for only 17--45\% of the active time
(Table~\ref{tab:overview}). Holding an allocation for a whole session would keep the
device from other users for the rest of the time, whereas the gateway releases it between
acquisitions, at the cost of a queue wait before each run.

\begin{table}[tbp]
  \caption{Tools of the \QMCP server by category. The last row is provided by the
    \texttt{qibocal-agent} proxy, which can also launch the server on a remote host, and
    \tool{get\_run\_figures} serves the plot view of the client rather than the model.}
  \label{tab:tools}
  \begin{ruledtabular}
  \begin{tabular}{ll}
    Category & Tools \\
    \hline
    Discovery     & \tool{calibrate}, \tool{get\_calibration\_context}, \\
                  & \tool{get\_protocol} \\
    Execution     & \tool{execute\_protocol}, \tool{get\_run}, \tool{cancel\_run} \\
    Inspection    & \tool{get\_run\_results}, \tool{get\_run\_figures}, \\
                  & \tool{get\_platform\_state}, \tool{search\_platform\_state} \\
    Platform      & \tool{update\_platform}, \tool{patch\_platform}, \\
                  & \tool{start\_session} \\
    Versions      & \tool{list\_versions}, \tool{diff\_platform}, \tool{save\_platform}, \\
                  & \tool{checkout\_platform} \\
    Notes         & \tool{append\_note}, \tool{get\_notes} \\
    Proxy         & \tool{list\_configurations}, \tool{switch\_configuration}, \\
                  & \tool{open\_reports} \\
  \end{tabular}
  \end{ruledtabular}
\end{table}

% =============================================================================
\section{Case studies}
\label{sec:cases}

The three case studies ask different things of the agent: executing a known chain of
protocols under close supervision, debugging an anomaly for which no procedure exists, and
developing a procedure for a search and then repeating it on further qubits. Each case states its
motivation and targets, the course of the work and its outcome, and closes with the problems
encountered, while the broader interpretation is left to Sec.~\ref{sec:discussion}.

All case studies ran on a chip with five flux-tunable transmons~\cite{Koch:2007hay},
operated by the agent through \QMCP, with one of the authors as operator.
Table~\ref{tab:overview} summarizes the three
sessions, while App.~\ref{app:setup} describes the hardware, the agent, and its
interaction with the operator.

\begin{table}[tbp]
  \caption{Overview of the three case studies. The recalibration excludes the
    investigation of Sec.~\ref{sec:case-lo}, which took place in the same project.
    Acquisition is the hardware time of the agent's protocols, and the hardware was busy
    for the given fraction of the active time, i.e.\ of the session without idle gaps
    longer than 20\,min.}
  \label{tab:overview}
  \begin{ruledtabular}
  \begin{tabular}{lccc}
     & Recalibration & LO artifact & Flux arcs \\
    \hline
    Supervision         & close & directed & close at first \\
    Protocol executions & 467     & 54      & 119 \\
    Acquisition         & 10.5\,h & 2.0\,h  & 0.7\,h \\
    Hardware busy       & 44\%    & 45\%    & 17\% \\
  \end{tabular}
  \end{ruledtabular}
\end{table}

% -----------------------------------------------------------------------------
\subsection{Supervised full-chip recalibration}
\label{sec:case-recal}

\paragraph{Motivation and targets.}
The occasion for the recalibration was a hardware change, in which the pump of the
traveling-wave parametric amplifier (TWPA)~\cite{Macklin:2015xkk} was moved from a
stand-alone generator to a spare output of the control cluster. A full-chip
recalibration is needed after every such change and chains dozens of dependent
protocols, from readout and single-qubit gates to flux lines and two-qubit gates. Most
of these steps are known in advance, but almost every one needs judgment to read a fit,
choose the next range, or decide whether a result is accurate enough. This combination of
a known procedure with judgment at each step makes the recalibration a natural first
test of whether an agent is useful.

A few weeks earlier, our team had calibrated the chip manually with the same \Qibocal
protocols, which shows that they work on this device and gives a reference for what the
agent could reach. The session started after the TWPA move, from a state that had also
drifted since the manual calibration, in which the readout of three qubits had collapsed
and the only defined two-qubit gate, on the pair 4-2, had degraded (Table~\ref{tab:recal}).
The operator asked for errors per Clifford from randomized benchmarking (RB)~\cite{Knill:2007aqr,Magesan:2010tmc} close to $10^{-3}$, assignment errors as low as
possible, and a controlled-Z (CZ) gate with a sudden-net-zero (SNZ) pulse~\cite{Negirneac:2021snz} on all four pairs, and required 4-2 to work before other pairs
were attempted.

\paragraph{Course of the session.}
The work followed the chain of dependencies, from the collapsed readout through
single-qubit gates to the two-qubit gates, starting from 4-2. Since 3-2 did not converge,
the operator asked the agent to recharacterize the flux line of q3, re-measuring its flux
arc, i.e.\ its frequency versus flux bias, and the distortion of its flux pulses with
Cryoscope~\cite{Rol:2020cryoscope}. This measurement reconstructs the response of the flux
line from the two equatorial components of the qubit state after flux pulses of
increasing duration, and the operator questioned why one of them stayed flat at the
shortest durations. The agent traced this to an artifact for flux
pulses shorter than about 8\,ns and showed that padding them with leading idle time, an option of the protocol, removes it.
A separate exchange concerned the padding of the SNZ pulse in \Qibolab, which places idle time before and after the pulse within its total duration.
The operator had raised this padding earlier, but the agent had set it aside after a single test in which it misread how the
padding enters the pulse duration. Once applied correctly, the SNZ padding
brought the CZ errors of 2-1 and 2-0 below 2\%, an improvement that interleaved RB~\cite{Magesan:2012xfe} revealed
while scans of the gate parameters did not, whereas 3-2 remained blocked by an apparent
defect on q3, the subject of Sec.~\ref{sec:case-lo}. Once that artifact was
understood, the agent calibrated 3-2, optimized the readout further, and refreshed all
gates with more precise benchmarking. The agent saved each change as a commit, together
with the benchmarks that supported it.

The operator set targets and budgets, approved saves, and corrected the agent's method in
about a third of the messages, mostly with physics knowledge that the agent lacked or did
not apply, for example by asking for a symmetric chevron~\cite{DiCarlo:2009alf} before any scan of gate
parameters, or by pointing out that an RB result whose uncertainty extends down to zero error
gives only an upper bound on the error, not a measured value. Many of the values that the agent set were not taken from a single fit, but
chosen from its analysis of several runs or together with the operator, so explicit edits
of single values outnumbered updates from fitted results.

\begin{table}[tbp]
  \caption{Calibration state at the start of the agent session (``start'') and at its
    end (``final''), with the targets set by the operator, as error rates with
    uncertainties on the last digits in parentheses. Single-qubit errors are errors per
    Clifford from RB, and CZ errors are from interleaved RB~\cite{Magesan:2012xfe}.}
  \label{tab:recal}
  \begin{ruledtabular}
  \begin{tabular}{lcccc}
         & \multicolumn{2}{c}{Assignment error [\%]} & \multicolumn{2}{c}{Error per Clifford [$10^{-3}$]} \\
    Qubit & start & final & start & final \\
    \hline
    q0 & 8--10 & 9.6 & 1.22(44) & 1.10(19) \\
    q1 & 28    & 5.6 & 0.94(41)\footnotemark[1] & 1.21(23) \\
    q2 & 37    & 4.7 & 3.7\footnotemark[1]      & 1.23(19) \\
    q3 & 38    & 3.5 & ---      & 1.23(7) \\
    q4 & 8     & 7.0 & ---      & 1.17(14) \\
    Target & & 1, later ${\sim}5$ & & ${\sim}1$ \\
    \hline
    Pair & \multicolumn{2}{c}{CZ error, start [\%]} & \multicolumn{2}{c}{CZ error, final [\%]} \\
    \hline
    4-2 & \multicolumn{2}{c}{17(10)}  & \multicolumn{2}{c}{1.62(20)} \\
    3-2 & \multicolumn{2}{c}{no gate} & \multicolumn{2}{c}{3.6(25)\footnotemark[2]} \\
    2-1 & \multicolumn{2}{c}{no gate} & \multicolumn{2}{c}{4.5(20)} \\
    2-0 & \multicolumn{2}{c}{no gate} & \multicolumn{2}{c}{6.8(16)} \\
    Target & \multicolumn{4}{c}{a CZ on every pair; 4-2 below 5 first} \\
  \end{tabular}
  \end{ruledtabular}
  \footnotetext[1]{Unreliable: stale classifier (q1), flat survival curve (q2).}
  \footnotetext[2]{A re-measurement later the same day gave 5.9(14)\%.}
\end{table}

\paragraph{Outcome.}
Table~\ref{tab:recal} compares the start of the session with the final state. The
errors per Clifford, close to $10^{-3}$ on all qubits, are comparable to those of the earlier
manual calibration, and the readout improved most where it had collapsed, although it stayed
above the target, a limit that the agent attributed to effects such as
measurement-induced transitions~\cite{Sank:2016mit} and amplifier compression. All four pairs ended with a CZ
gate, and the 4-2 gate reached an error comparable to that of the manual calibration. In
the final state, the pairs 2-1 and 2-0 had higher errors than right after their calibration on the first day,
which we attribute to drift over the following days and to the move of the q2 drive LO in
between, while 3-2 was limited by the LO artifact of Sec.~\ref{sec:case-lo}. Most of the acquisition time went to tuning two-qubit gates with
chevrons and scans of the parameters of the SNZ
pulse~\cite{Negirneac:2021snz}.

\paragraph{Problems encountered.}
The agent's errors fell into a few recurring kinds. It launched expensive scans without
coarse pre-scans, once losing almost an hour, and it trusted quantities that the protocols
derive rather than measure, such as the ``effective temperature'' that the readout
classification computes from the assignment error itself, which it repeatedly read as a
measurement of thermal population. It also calibrated coupled qubits simultaneously, so
that their ZZ coupling biased the single-qubit calibration of q2, the qubit coupled to
all the others. Some errors
recurred after the operator had corrected them, while the agent caught others itself once
an inconsistency became visible.

% -----------------------------------------------------------------------------
\subsection{Diagnosis of a local-oscillator artifact}
\label{sec:case-lo}

\paragraph{Motivation and targets.}
During the recalibration the 3-2 gate remained blocked by features that pointed to a
defect on q3. They were a dip of $T_1$ near 5.84\,GHz, extra lines in the 3-2 chevron, and
a band in the qubit-flux scan of q3, a spectroscopy versus flux bias. The resonator-flux
scan, which measures the readout resonator alone, did not show this band. The
agent had attributed them to a two-level system (TLS)~\cite{Muller:2019tls} and had called the TLS ``proven''.
Whether the features came from a defect or from the setup decided whether the 3-2 pair
could be operated near its natural working point, which lay just below the frequency
at which the perturbed band began. The operator therefore asked the agent
to explain them, in a task with no known procedure. This kind of open-ended debugging lies
outside calibration graphs, which encode known procedures, and the request fixed only the
standard of evidence, a root cause proven by experiment.

\begin{figure}[tbp]
  \centering
  \includegraphics[width=\columnwidth]{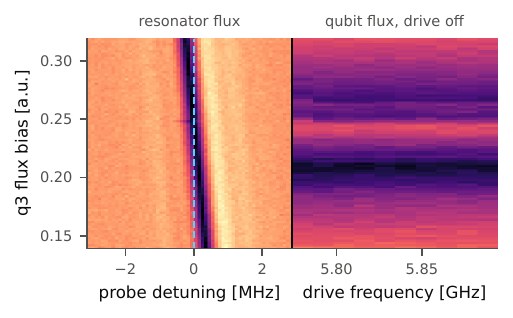}
  \caption{The two scans of q3 whose disagreement led to the diagnosis, over the same flux
    biases and on the same color scale. Left, the resonator-flux scan versus the detuning
    from the fixed probe frequency (dashed line). Right, the qubit-flux scan with the drive off,
    read out at that probe frequency. Every column on the right should repeat the left map
    along the line, while its bright and dark bands sit at other biases.}
  \label{fig:scans}
\end{figure}

\paragraph{Course of the investigation.}
The operator chose the first experiments and
pointed out the band of q3 as the feature to explain. The agent proposed several
explanations in turn, and retracted two of them after its own checks
(Table~\ref{tab:hyp}). The operator then raised the decisive inconsistency
(Fig.~\ref{fig:scans}). With the drive off, a qubit-flux scan only reads out the resonator
at a fixed probe frequency for each flux bias. The resonator-flux scan measures the same
quantity along that probe frequency, so the two should have agreed, but they differed. When the agent kept proposing
partial explanations, the operator asked it to check the consistency of its hypotheses
before running further experiments, and to look for discrepancies in the acquisition code
of the two protocols.

\begin{table}[tbp]
  \caption{Hypotheses for the q3 anomaly, in the order in which they were considered, with
    the observation that decided each one.}
  \label{tab:hyp}
  \begin{ruledtabular}
  \begin{tabular}{p{0.37\columnwidth}p{0.40\columnwidth}l}
    Hypothesis & Deciding observation & Outcome \\
    \hline
    \raggedright q3 couples to a TLS near 5.84\,GHz & \raggedright $T_1$ dip; explained instead by the q2 LO, not re-measured & superseded \\
    \raggedright A defect couples to the resonator of q3 & \raggedright the resonator of q4 shifts by the same amount & retracted \\
    \raggedright The band is the resonator moving under the fixed probe & \raggedright correlation with the resonator map only 0.56 & retracted \\
    \raggedright The qubit-flux scan reads out at a wrong probe frequency & \raggedright probe steps of 20 and 100\,kHz agree & excluded \\
    \raggedright The resonator drifted between the scans & \raggedright a repeated resonator-flux scan agrees & excluded \\
    \raggedright q3 is excited by its own drive or LO & \raggedright band persists with zero drive and the q3 LO at 6.5\,GHz & excluded \\
    \raggedright The relaxation time between shots matters & \raggedright difference persists at 100\,\textmu s & excluded \\
    \raggedright The timing within a shot matters & \raggedright drive-off scans with 8\,ns, 2\,\textmu s, and 10\,\textmu s idle agree & excluded \\
    \raggedright The two protocols send different programs or configurations & \raggedright compiled offline: equivalent programs, but the qubit-flux scan connects a drive sequencer & confirmed \\
    \raggedright The q2 drive LO at 5.800\,GHz leaks to q3 & \raggedright band edge follows the LO moved to 5.70 and 5.90\,GHz (Fig.~\ref{fig:lo}) & confirmed \\
  \end{tabular}
  \end{ruledtabular}
\end{table}

\begin{figure}[tbp]
  \centering
  \includegraphics[width=\columnwidth]{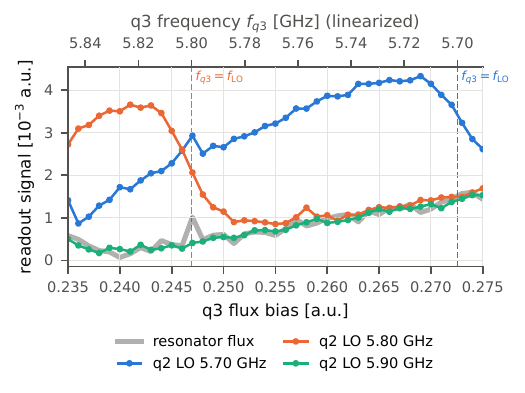}
  \caption{Readout signal of q3 at a fixed probe frequency versus its flux bias. The gray
    line is a resonator-flux scan, with no drive sequencer connected. The colored lines are
    drive-off qubit-flux scans with the q2 drive LO at three frequencies. The band edge
    follows the bias at which q3 crosses the LO frequency (dashed lines; top axis from a
    linearized arc), and the scans agree once the LO is moved above the scanned range.}
  \label{fig:lo}
\end{figure}

From there the agent worked alone. It excluded, with one run each, the experimental
causes it could test directly, such as drift and timing, and since none of them explained the difference, it compiled both
protocols offline against the mock of the Qblox driver in \Qibolab and compared what they
would send to the instruments. These are the sequencer programs, written in Q1ASM, the
assembly language of the Qblox sequencers, and the configuration of each module. The programs were equivalent, and the only relevant
difference was in the configuration, since the qubit-flux protocol connects a drive
sequencer on the electronics module that drives both q2 and q3, which enables the
module's outputs. Listing that module's LOs showed the q2 drive LO at exactly 5.800\,GHz, which is
the frequency of q3 at the flux bias where the perturbed band in its qubit-flux scan begins. The agent confirmed this
predictively by moving the LO (Fig.~\ref{fig:lo}). With the LO above the frequencies of q3
in the scan, the band vanished and the two scans agreed, while with the LO lower the edge
moved to the bias at which q3 crosses the new LO frequency. The search took less than an hour after the redirection, with a few
minutes of acquisition, and App.~\ref{app:lo} collects its quantitative evidence, the
path by which the LO reaches q3, and an excerpt of the agent's reasoning.

\paragraph{Outcome.}
The 3-2 pair became usable once the q2 drive LO was moved, as its chevron became a single
symmetric swap (Fig.~\ref{fig:chev32}) and its CZ error, 12.7\% before the move, reached 3.6\% after further tuning
(Table~\ref{tab:recal}). The
artifact was relocated rather than removed, because no LO frequency reachable for q2
avoids every working point of its neighbors. The mechanism by which a leaking tone shifts
the q3 readout over a whole frequency range was not investigated further, since moving the
LO was enough for the calibration.

\paragraph{Problems encountered.}
The agent claimed more than its evidence supported, and some of these claims appeared
in a public report that it wrote~\cite{qrc9}. It declared
the TLS on q3 ``proven'' from the $T_1$ dip and stated it in an earlier report, and
during the investigation it reported two explanations before retracting them. Its
``drive-off'' control had kept the sequencer connected, so it could not exclude the LO,
yet the agent concluded that the drive module was ruled out shortly before it found the
LO on that very module. The $T_1$ dip was not re-measured after the LO was moved, so the LO superseded the TLS as an explanation without excluding it, and the
attribution of the dip to the LO is an inference.

% -----------------------------------------------------------------------------
\subsection{Flux-arc tracking}
\label{sec:case-flux}

\paragraph{Motivation and targets.}
A map of each qubit's frequency along its flux arc, from the upper sweet spot at the
frequency maximum toward the lower sweet spot at half a flux quantum, helps to choose idle
and interaction points. Such points should avoid TLSs and LO crossings, which the previous
case showed to matter. Measuring such a map manually takes much of an operator's time, because every
point needs its own settings, while automating it requires a procedure that copes with
conditions changing along the arc. Among other effects, the qubit line becomes narrow and
shallow, the dispersive contrast~\cite{Blais:2020wjs} survives only in the phase at low frequency, and each
point needs its own LO placement to respect the intermediate-frequency (IF) range of the
electronics and keep image sidebands out of the scan. The operator asked the agent to
track the arcs of all five qubits and to locate their lower sweet spots, without changing
the platform.

\paragraph{Course of the session.}
The agent first measured the arc near each sweet spot and the resonator response over the
full bias range, which locates the lower sweet spots roughly. On q1 it then developed the
tracking method, after two-dimensional scans away from the sweet spot had shown nothing.
Meanwhile the operator tuned the acquisition settings and, whenever the agent reached a
hardware limit, chose among the options it proposed, such as moving the drive LO per point. The method is
a sequence of one-dimensional spectroscopies at successive biases, each with its own flux
offset, LO, drive frequency, probe frequency, and drive amplitude, passed as per-run
overrides. With them the probe followed the measured resonator, the LO kept the IF in range
and the image sideband out of the scan, and the drive rose where the line faded and fell
where it broadened. An arc model refitted after every point predicted where to look next,
while the agent read the phase where the magnitude contrast was lost and rejected fits
that locked onto noise. The agent transferred the
method to q0 and then, on request, wrote a playbook from these two qubits, with the
problems it had met and their workarounds, which it applied almost unchanged to the
remaining qubits. Asked to cross the lower sweet spot, which lay below the lowest drive frequency of the setup, about 1.5\,GHz since the LO cannot go below 2\,GHz and the IF is limited to 500\,MHz, the agent measured pairs of points at equal frequency on both sides of it,
whose midpoint gives its position from the symmetry of the arc alone, independently of
the fitted model.

\begin{figure}[tbp]
  \centering
  \includegraphics[width=\columnwidth]{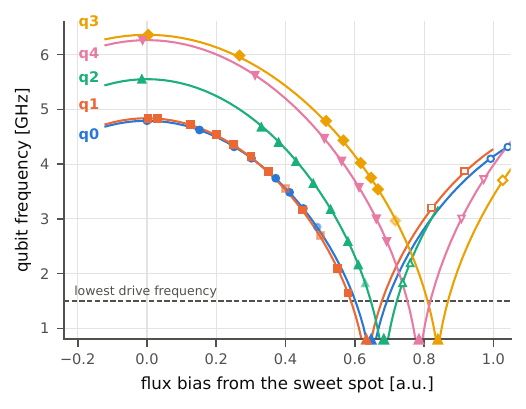}
  \caption{Flux arcs of the five qubits tracked by the agent. The bias is shifted to each
    sweet spot and oriented toward the lower sweet spot. Filled markers are near-side points,
    hollow markers far-side (mirror) points, and faded markers low-confidence points.
    Lines show the arc model, folded at the lower sweet spot (triangles), which was obtained
    from mirror pairs. The dashed line marks the lowest drive frequency of the setup, about 1.5\,GHz.}
  \label{fig:flux}
\end{figure}

\begin{table}[tbp]
  \caption{Flux-arc tracking per qubit, in the order in which the qubits were tracked,
    starting from q1, on which the method was developed. Points are counted on the near
    and far side of the lower sweet spot, whose position is the flux bias obtained from
    mirror pairs. Wall times, in minutes, exclude the initial scans of all qubits, and
    lowest frequencies are in GHz.}
  \label{tab:arcs}
  \begin{ruledtabular}
  \begin{tabular}{lcccc}
    Qubit & Wall time & Points & Lowest $f$ & Lower sweet spot \\
    \hline
    q1 & 47\footnotemark[1] & 11 + 2 & 1.64 & $+0.6034(7)$ \\
    q0 & 22 & 7 + 2  & 2.85 & $-0.3956(7)$ \\
    q3 & 22 & 7 + 1  & 2.97 & $+0.7725(10)$ \\
    q4 & 20 & 6 + 2  & 2.59 & $+0.6730(10)$ \\
    q2 & 27 & 8 + 2  & 1.83 & $+0.6538(5)$ \\
  \end{tabular}
  \end{ruledtabular}
  \footnotetext[1]{Includes the development of the method and a wait in the SLURM queue.}
\end{table}

\paragraph{Outcome.}
All five arcs were tracked, and Fig.~\ref{fig:flux} shows the measured points of each qubit against the arc model, with the far-side points that fix its lower sweet spot. The mirror pairs
improved the precision of the lower sweet spots over the resonator scan
(Table~\ref{tab:arcs}). Their uncertainties come from the frequency resolution of the
pairs alone, so they leave out drift of the flux bias, and the value of q3 rests on a
single pair. A fit of the arcs with junction asymmetry, which we made after the session,
gives asymmetries of a few percent and the same lower sweet spots, with minimum
frequencies below the lowest drive frequency, so the lower sweet spots exist but were out of reach. The wall time of q1 includes the development of the method and a wait in the SLURM queue behind another user's job,
while the other four qubits took comparable times, the longest for q2, which reached the
lowest frequency among them and had the strongest power broadening. Once the method was established,
a qubit thus took under half an hour, and the runs in which the qubit was not found,
about a third on the first two qubits, became less frequent on the next one and absent on the last
two.

A second task of this kind, in which a procedure worked out on one qubit is repeated on the others, is reported in App.~\ref{app:gates}. There the
agent was asked to set each qubit, one at a time, to a series of flux biases and to
recalibrate its single-qubit gate at each of them, up to RB. The appendix shows how the
agent adapted its procedure to each bias point and how, after an interactive session on
the first qubit, it recalibrated the remaining qubits from a single prompt each, with the
corrections of the operator moved to edits of its skill between sessions.

\paragraph{Problems encountered.}
On q0 and q3 the qubit was not found at the lowest frequencies, because the
signal-to-noise ratio set a limit before the drive frequency did. Some early runs were wasted on a
misread scan parameter and on two-dimensional scans that showed nothing.

% =============================================================================
\section{Discussion and outlook}
\label{sec:discussion}

Across the three case studies the involvement of the operator followed a common pattern,
concentrated at the start of a task and decreasing once the task had been made explicit,
as after the redirection of the diagnosis and after the playbook of the flux-arc tracking
(Sec.~\ref{sec:cases}), and as confirmed by the single-prompt sessions of
App.~\ref{app:gates}. The agent was therefore not autonomous when first confronted with a
task, while it could perform non-trivial tasks independently after a relatively short
supervised adaptation to the task, in which an expert supplied the physics, the strategy,
and the acceptance criteria, and whose outcome can be kept in playbooks and notes rather
than in the model. Other agents for quantum hardware show the same dependence on expert
input encoded outside the model, whether as skills distilled from expert
practice~\cite{Xu:2026vibe}, as context that researchers refined over several
months~\cite{Yankelevich:2026case}, or as a strategy developed under supervision and
recorded as a versioned policy~\cite{Hou:2026strategy}.

How far this autonomy extends, and when an adaptation can be considered complete, remains
uncertain and depends on the task. A misread scan costs minutes, whereas a platform update
accepted on a derived quantity propagates to every later step, so the required reliability
differs between exploratory runs and accepted platform updates. Throughout the sessions,
review by the operator was the only safeguard against plausible but unsupported
conclusions, such as the defect on q3 that the agent had called ``proven''. An agentic
workflow for neutral atoms reported the same, since only review by a domain expert
detected a plausible but incorrect hardware diagnosis~\cite{Dalyac:2026zlx}. The
arrangement that proved effective kept the expert responsible for the strategy and for
accepting results, while the share of execution and analysis left to the agent grew with
the maturity of the procedure.

The errors that called for corrections were systematic, which suggests how the outcome of
an adaptation can be preserved. During the recalibration they fell into a few kinds,
namely neglect of cost, trust in derived quantities, and weak statistics
(Sec.~\ref{sec:case-recal}), and some of them recurred within the same project after the
operator had corrected them. A correction given in conversation is thus not reliably
retained by the model, and an adaptation is of lasting use only when its outcome is stored
outside it. The playbook of the flux-arc tracking and the strategy notes of the
recalibration served this purpose as documents that the agent wrote for its own use. The
tooling can encode the same information in a more structured form, since protocols could
label which outputs are measured and which are derived, return cost estimates before a job
is queued, and report when a benchmark gives only a bound. Acceptance criteria attached to
each step, as in the skills of Ref.~\cite{Xu:2026vibe}, serve the same purpose, and
listing the physical reasons for which a measurement can fail in such skills has been
found to improve the performance of an agent~\cite{Yankelevich:2026case}.

\QMCP gives the agent a fixed interface to a curated library of protocols.
Reference~\cite{Li:2026ydy} deliberately abandons this architecture in favor of tools
generated on the fly, arguing that MCP excels in everyday software while research
laboratories depend on evolving hardware and procedures. In our sessions a generic
protocol execution with per-run overrides covered the needs that the library did not
foresee, from moving an LO for a single scan to the whole tracking method of
Sec.~\ref{sec:case-flux}, which set the bias, LO, and probe of every point, while every
acquisition stayed within protocols that the calibration framework validates and records.
The cost of this choice is that a protocol missing from \Qibocal is out of reach of the
agent through \QMCP, although the agent could still read and compile code through the
shell of its client, as it did in Sec.~\ref{sec:case-lo}, and we return to this limit in
the outlook. QMClaw divides the work differently, keeping a rule engine and rules learned
from calibration records on the fast path and reserving the LLM for natural-language
interaction, high-level task understanding, and exceptions~\cite{Fan:2026tte}.

Even in the most hardware-intensive cases the hardware was busy for less than half of the
active time (Table~\ref{tab:overview}), with the rest going to the agent's analysis, the
operator's replies, and queueing. Shorter sessions therefore depend more on fewer
exchanges between agent, operator, and queue than on faster protocols, and the flux-arc
tracking shows that a completed adaptation reduces them. Independent protocols could also
run in parallel on disjoint qubits, the agent could prepare the next step while a job
runs, and supervision could be limited to the decisions that require it.

The sessions tested the software stack as well, since besides calibrating they produced a proposed fix
for \Qibocal, a list of issues for \QMCP, and the discovery of an LO leak enabled by the
instrument driver. An agent that exercises many protocols in a short time and reports
inconsistencies in writing thus acts as an integration test, a benefit that does not
depend on how much of the calibration is eventually automated.

The evidence for these conclusions comes from one chip, one model family, and one
operator, and the counts of interventions and errors rest on the classification of the
operator, who is also one of the authors and whose own experience with the agent grew over
the sessions. Further devices would show how the results vary, although any new device
lies partly outside what was tested before. Since chips of the same family share most of
their architecture and control electronics, playbooks and notes written on one device
should largely apply to the next, so we expect an adaptation to be needed again on new
devices, but a shorter one as such material accumulates. The policy of
Ref.~\cite{Hou:2026strategy}, with its quality criteria and stopping rules, has already
been carried across five NMR processors and refined on each. How fast it shortens over
repeated tasks, cool-downs of the same chip, and new devices remains unknown. LLM sessions
are also not reproducible in detail, since the outputs of language models can vary between
identical requests even at temperature zero, as measured for code generation with
ChatGPT~\cite{Ouyang:2025nondet} and for benchmark tasks across several
models~\cite{Atil:2024nondet}. The record of notes, runs, and versions mitigates this only
on the hardware side, so each case study is a single realization, and a systematic
evaluation would need repeated sessions, for example with replays and blinded comparisons
against an expert as in Ref.~\cite{Gomez:2026hera}. Finally, \QMCP is not a safety layer,
so the operator remains responsible for hardware limits and budgets.

The most direct next test is the autonomous mode of Sec.~\ref{sec:architecture} on tasks
to which the agent has already been adapted, such as those of Sec.~\ref{sec:cases}, which
would also measure how well a playbook transfers between sessions and devices. The
restriction to the existing protocol library can be lifted without giving up its
structure. The agent could write new protocols, typically variants of built-in ones, as
ordinary \Qibocal protocols kept in a versioned repository and executed only at a recorded
commit. Such protocols remain repeatable and portable to other platforms like the built-in
ones, instead of being disposable code generated for a single session. Versions are git
commits, which make them reviewable with ordinary tools but are inefficient for frequent
updates of large calibration data, so a dedicated data layer could store accepted states
more efficiently while keeping the same review. Other natural steps are operation on
further platforms and electronics, a safety layer that enforces hardware limits
independently of the agent, comparisons with procedural calibration on the same tasks, and
the use of open models. Such a safety layer could be complemented by testing an agent in
an emulated sandbox before it reaches hardware, as proposed for tool-using agents in
general~\cite{Ruan:2024toolemu}.

% =============================================================================
\section*{Code availability}
The \QMCP code used in this work is available at
\href{https://github.com/qiboteam/qibocal-mcp}{\texttt{https://github.com/qiboteam/qibocal-mcp}},
and Sec.~\ref{sec:architecture} describes version 0.1.0, archived on
Zenodo~\cite{qibocalmcp_v010}. The case studies ran on development versions preceding it,
and the only functional change since then is the presentation of report images to the
model, as the data alone with a textual description.

\section*{Use of AI tools}
Claude (Anthropic) was used to operate the calibration through \QMCP and to assist in
drafting this manuscript. It is not an author. The authors take full responsibility for
the content.

\acknowledgments
We thank the Quantum Computing Hardware group of the Quantum Research Center at the
Technology Innovation Institute for providing the five-qubit chip used in this work and
for the laboratory support that made the measurements possible.

\appendix
% =============================================================================
\section{Experimental setup}
\label{app:setup}

All case studies ran on \texttt{qw5q\_platinum}, a chip with five flux-tunable transmons
in a star topology, in which the hub q2 is coupled to q0, q1, q3, and q4. The chip is
controlled by a Qblox cluster, where two QCM modules provide the flux bias and pulses and
three QCM-RF modules provide the drive, each serving two qubits or, in the last one, one
qubit and the pump of the TWPA. A single QRM-RF module reads out all five qubits, which
are frequency-multiplexed on one feedline. The chip is shared with other users through a
SLURM queue, so the agent's jobs could wait behind someone else's.

The agent ran on Claude Sonnet~5.5 (Anthropic), except for the final stage of the
diagnosis of Sec.~\ref{sec:case-lo}, including the work behind its last report, which ran on
Claude Fable~5.1. It ran in a desktop LLM client that started the
\QMCP server on the cluster over SSH, so that each protocol execution was dispatched as
its own SLURM job. Results came back as tables and report images, which the agent
inspected before accepting or rejecting the resulting platform update. The operator, one
of the authors, interacted through the same chat, with an involvement that ranged from
turn-by-turn supervision with explicit time budgets to unattended windows, in which the
agent worked without asking for confirmation.

The time figures of Table~\ref{tab:overview} come from two sources. Active time is
computed from the timestamps of the chat log, as the session wall time without idle gaps
longer than 20\,min, while acquisition is the sum of the per-run timing that \Qibocal
stores in each report. Their ratio measures how much of a session kept the hardware
busy, and the remainder went to the agent's analysis, the operator's replies, and
queueing.

% =============================================================================
\section{Details of the local-oscillator diagnosis}
\label{app:lo}

This appendix collects more detailed evidence behind the diagnosis of
Sec.~\ref{sec:case-lo}, the path by which the q2 drive LO reaches q3, and its effect on
the 3-2 gate.

\paragraph{Evidence.}
Inside the band of perturbed readout of q3 (Figs.~\ref{fig:scans}
and~\ref{fig:lo}), the drive-off qubit-flux scan placed the resonator of q3 lower than the
resonator-flux scan by about twice its dispersive shift, as expected if q3 were partly
excited, while outside the band the two scans agreed. A dispersive-shift measurement at a
bias inside the band showed the same shift, also with the LO of q3 moved far away, which
isolated the connected drive sequencer, rather than a drive pulse or the LO of q3 itself,
as the cause. Mapped onto the flux arc of q3, the band edge falls at 5.800\,GHz, the
stored frequency of the q2 drive LO. With that LO moved above the scanned range the two
scans agreed, and with the LO moved lower the edge followed it to the bias at which q3
crosses the new frequency (Fig.~\ref{fig:lo}).

\paragraph{Leakage path.}
Once compiled, the protocols behind the two scans ran the same loops (shots outermost,
then flux bias, then frequency), and their programs differed only in the swept frequency,
the probe for the resonator-flux scan and the zero-amplitude drive for the qubit-flux
scan, and in the drive sequencer that the latter connects on the module serving q2 and
q3. Whenever a sequencer of a module is connected, the Qblox driver of \Qibolab enables the
RF outputs of the whole module, including the q2 drive output with its LO at
5.800\,GHz. Every protocol that drives
q2 or q3 therefore ran with this tone on, while readout-only protocols never did. The same artifact
should be expected wherever the flux arc of a qubit crosses the drive LO of another qubit
on the same module.

\begin{figure}[tbp]
  \centering
  \includegraphics[width=\columnwidth]{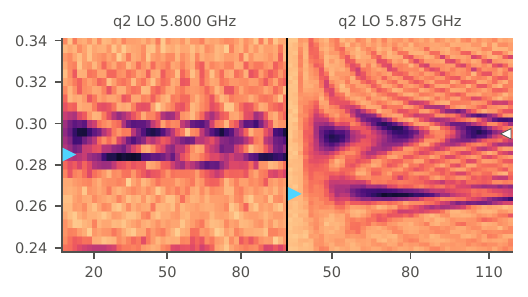}
  \caption{Chevron of the 3-2 pair with a rectangular flux pulse on q3, as the excited
    population of q3 (color scale from 0, dark, to 1, light) starting from $|11\rangle$,
    versus the pulse duration in ns (horizontal) and the pulse amplitude in arbitrary
    units (vertical, shared). Left, with the q2 drive LO at the stored 5.800\,GHz.
    Right, after the LO was moved to 5.875\,GHz, with more shots and longer durations. The cyan triangles mark the line that q3 shows alone at each LO
    frequency, and the white one the $|11\rangle \leftrightarrow |20\rangle$ resonance.}
  \label{fig:chev32}
\end{figure}

\paragraph{Effect on the 3-2 gate.}
With the states labeled $|q3\,q2\rangle$, the $|11\rangle \leftrightarrow |20\rangle$
interaction of the pair lies only 13\,MHz from the tone, which plausibly made it
unusable, so that the gate had been calibrated at the
$|11\rangle \leftrightarrow |02\rangle$ crossing instead. In a pulsed swap map with q3 alone excited, the line attributed to a
defect followed the q2 LO across four LO frequencies, while the q3-q2 swap stayed in
place. In the chevron (Fig.~\ref{fig:chev32})
this line sat next to the $|11\rangle \leftrightarrow |20\rangle$ resonance with the LO at
5.800\,GHz, and moved away from it with the LO at 5.875\,GHz, the value adopted for the
platform, to a smaller amplitude, since the flux pulse lowers the frequency of q3, which
therefore reaches a higher LO frequency with a weaker pulse. A weaker pair of lines at lower amplitudes, seen only with both qubits excited, was not
covered by any measurement after the move, so whether it depends on the LO remains open.

\paragraph{Attribution.}
No message from the operator mentioned the q2 drive LO before the agent did. The excerpt
below, taken from the agent's intermediate reasoning, shows the step from the compiled
programs to the LO and its test.

\begin{center}
  \fbox{\parbox{0.95\columnwidth}{\footnotesize\raggedright
    \textit{Excerpt of the agent's intermediate reasoning during the root-cause search
    (verbatim, abridged; times UTC, Nov~6).}\\[4pt]
    \textbf{19:04}\enspace The 8\,ns and 2\,\textmu s runs match, so timing is ruled out;
    I'm now compiling both sequences with the qibolab Qblox mock to diff their Q1ASM.\\[2pt]
    \textbf{19:17}\enspace The dispersive shift shows q3 is already excited whenever its
    drive sequencer is connected, regardless of pulse. I'm checking which LOs share that
    module [\dots]\\[2pt]
    \textbf{19:19}\enspace [\dots] I suspect q2's drive LO, which is set to 5.800\,GHz on
    the same module, and I'm testing it by moving that LO to 5.9\,GHz and then 5.7\,GHz.\\[2pt]
    \textbf{19:21}\enspace The zero-drive qubit\_flux scan now matches resonator\_flux
    (correlation 0.95, RMS 0.14) after q2's drive LO moved to 5.90\,GHz [\dots]}}
\end{center}
% end on a text line, not on the unbreakable box above, so that revtex balances the
% last columns correctly and keeps the space above the bibliography rule
\par\noindent\strut

% =============================================================================
\section{Gate calibration along the flux arc}
\label{app:gates}

The flux-arc tracking of Sec.~\ref{sec:case-flux} showed that a procedure worked out
under supervision can be repeated on further qubits with little intervention. To see
whether this holds for a more complex task, we let the agent recalibrate the single-qubit gate
of each qubit at a sequence of flux biases, within half the distance from the upper to the
lower sweet spot. Each point then needs a chain of about ten runs, from spectroscopy and
the $\pi$ pulse through readout and coherence times to RB, instead of a single
spectroscopy. The sessions ran after the case studies on the same chip, one per qubit, on
Claude Opus~5.5, and after each session the knowledge that the agent had built up was
distilled into a skill, by Claude Fable~5.1, which the next session used.

\begin{figure}[tbp]
  \centering
  \includegraphics[width=\columnwidth]{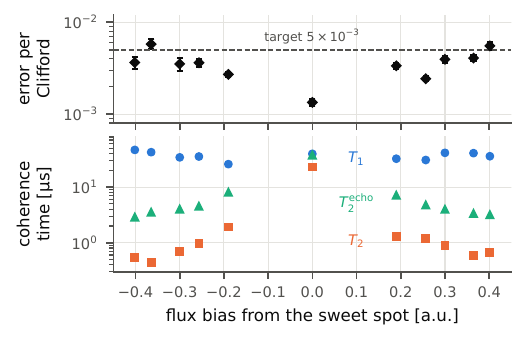}
  \caption{Gate calibration of q4 versus the bias from the sweet spot, with
    mirror points. Top, error per Clifford from RB; the dashed line at $5\times10^{-3}$
    is the sweet-spot target, set in the q0 session and kept in the skill. Bottom, $T_1$,
    $T_2^\mathrm{echo}$, and $T_2$ from the dedicated
    resonant run. In the bottom panel the fit uncertainties are smaller than the markers and are not shown.}
  \label{fig:gates}
\end{figure}

\paragraph{What carried over.}
The pattern of the arc tracking held. The first session, on q0, was interactive, and the
operator steered the strategy and approved every platform update, while the sessions on
q1 to q4 ran autonomously from a single prompt each, with a similar number of runs per
point in substantially less time per point, partly because the session on q0 also waited
for the approvals of the operator. The hardware was
busy for a quarter of the wall time or less, as in the arc tracking, and the calibrated
gates kept errors per Clifford of $1$--$9\times10^{-3}$ at every calibrated point, as the
agent reported (Fig.~\ref{fig:gates} for q4).

\paragraph{What changed.}
Two differences stand out. The more important one is that the corrections moved out of
the sessions. Instead of steering the agent while it worked, the operator edited the skill
between sessions, after each autonomous session except the last one, on q4, which needed
no change. Each edit still required the operator to recognize what was suboptimal, for
example that the agent ran long, high-resolution experiments that did not improve the
results, sampled oscillating signals far into their decayed part, took $T_2$ from a
detuned Ramsey fit instead of the dedicated run, or dropped mirror points to stay within
its time budget. The second difference is that the longer chain met a problem that the
arc tracking never did, the topology of the chip. Lowering the frequency of q2, the qubit
coupled to all the others, brought it across the frequencies of q0 and q1, and two points
were lost before the agent moved past the crossing. The skill was then extended to check
for such crossings before planning and to move the interfering qubit away, a step that the
last session did not need and that remains untested. Neither difference contradicts the
arc tracking, but the second suggests that a procedure written by the agent stays
specific to the conditions in which it was developed, so that each new kind of condition
still passes through the operator.

\bibliography{references}

@article{Efthymiou:2020bpl,
    author = "Efthymiou, Stavros and Ramos-Calderer, Sergi and Bravo-Prieto, Carlos and P{\'e}rez-Salinas, Adri{\'a}n and Garc{\'\i}a-Mart{\'\i}n, Diego and Garcia-Saez, Artur and Latorre, Jos{\'e} Ignacio and Carrazza, Stefano",
    title = "{Qibo: a framework for quantum simulation with hardware acceleration}",
    eprint = "2009.01845",
    archivePrefix = "arXiv",
    primaryClass = "quant-ph",
    doi = "10.1088/2058-9565/ac39f5",
    journal = "Quantum Sci. Technol.",
    volume = "7",
    number = "1",
    pages = "015018",
    year = "2022"
}

@article{Efthymiou:2023att,
    author = "Efthymiou, Stavros and others",
    title = "{Qibolab: an open-source hybrid quantum operating system}",
    eprint = "2308.06313",
    archivePrefix = "arXiv",
    primaryClass = "quant-ph",
    reportNumber = "TIF-UNIMI-2023-14, CERN-TH-2023-142",
    doi = "10.22331/q-2024-02-12-1247",
    journal = "Quantum",
    volume = "8",
    pages = "1247",
    year = "2024"
}

@unpublished{Pasquale:2024dkm,
    author = "Pasquale, Andrea and others",
    title = "{Qibocal: an open-source framework for calibration of self-hosted quantum devices}",
    eprint = "2410.00101",
    archivePrefix = "arXiv",
    primaryClass = "quant-ph",
    reportNumber = "TIF-UNIMI-2024-16, CERN-TH-2024-160",
    month = "9",
    year = "2024"
}

@unpublished{Kelly:2018gey,
    author = "Kelly, Julian and O'Malley, Peter and Neeley, Matthew and Neven, Hartmut and Martinis, John M.",
    title = "{Physical qubit calibration on a directed acyclic graph}",
    eprint = "1803.03226",
    archivePrefix = "arXiv",
    primaryClass = "quant-ph",
    month = "3",
    year = "2018"
}

@unpublished{Li:2026ydy,
    author = "Li, Shiheng and others",
    title = "{Large Language Model-Assisted Superconducting Qubit Experiments}",
    eprint = "2603.08801",
    archivePrefix = "arXiv",
    primaryClass = "quant-ph",
    month = "3",
    year = "2026"
}

@misc{mcp,
  author       = {{Model Context Protocol contributors}},
  title        = {{Model Context Protocol} Specification, version 2025-11-25},
  year         = {2025},
  howpublished = {\url{https://modelcontextprotocol.io/specification/2025-11-25}},
  note         = {Introduced by Anthropic in 2024; hosted by the Agentic AI Foundation (Linux Foundation) since December 2025}
}

@misc{qibocalmcp_v010,
  author       = {Candido, Alessandro and Stegeman, Roy and Ballerio, Lorenzo},
  title        = {{Qibocal MCP}},
  year         = {2026},
  version      = {v0.1.0},
  publisher    = {Zenodo},
  doi          = {10.5281/zenodo.24554575},
  howpublished = {\url{https://doi.org/10.5281/zenodo.24554575}},
  note         = {Version 0.1.0}
}

@misc{qibocal_zenodo,
  author       = {Pasquale, Andrea and others},
  title        = {{Qibocal}},
  publisher    = {Zenodo},
  doi          = {10.5281/zenodo.7662184},
  howpublished = {\url{https://doi.org/10.5281/zenodo.7662184}}
}

@misc{qibolab_zenodo,
  author       = {Efthymiou, Stavros and others},
  title        = {{Qibolab}},
  publisher    = {Zenodo},
  doi          = {10.5281/zenodo.7748526},
  howpublished = {\url{https://doi.org/10.5281/zenodo.7748526}}
}

@misc{qrc9,
  title         = {qw5q\_platinum: rectangular chevrons, spectator lines, and the q3 defect near 5.84\,{GHz}},
  year          = 2026,
  howpublished  = {\url{https://github.com/alecandido/qrc/discussions/9}},
  note          = {{GitHub} discussion written by the agent (Claude) and posted by A.~Candido, 6 November 2026}
}

@misc{zi_laboneq,
  author       = {{Zurich Instruments}},
  title        = {{LabOne Q}: software framework for quantum computing control, and {LabOne Q} Applications Library},
  year         = {2026},
  howpublished = {\url{https://github.com/zhinst/laboneq}, \url{https://github.com/zhinst/laboneq-applications}},
  note         = {Accessed 2026-11-24}
}

@misc{qm2025qualibrate,
  author       = {{Quantum Machines}},
  title        = {{QUAlibrate}: calibration software for large-scale quantum computers},
  year         = {2025},
  howpublished = {\url{https://qualibrate-docs.quantum-machines.co}},
  note         = {Accessed 2026-11-24}
}

@article{Baum:2021rl,
  author  = {Baum, Yuval and Amico, Mirko and Howell, Sean and Hush, Michael and Liuzzi, Maggie and Mundada, Pranav and Merkh, Thomas and Carvalho, Andre R. R. and Biercuk, Michael J.},
  title   = {{Experimental Deep Reinforcement Learning for Error-Robust Gate-Set Design on a Superconducting Quantum Computer}},
  journal = {PRX Quantum},
  volume  = {2},
  number  = {4},
  pages   = {040324},
  year    = {2021},
  doi     = {10.1103/PRXQuantum.2.040324},
  eprint = {2105.01079},
  archivePrefix = {arXiv},
  primaryClass = {quant-ph}
}

@article{Sivak:2026rlqec,
  author  = {Sivak, Volodymyr and others},
  title   = {{Reinforcement learning control of quantum error correction}},
  journal = {Nature},
  volume  = {655},
  pages   = {879--884},
  year    = {2026},
  doi     = {10.1038/s41586-026-10759-2},
  eprint  = {2511.08493},
  archivePrefix = {arXiv},
  primaryClass  = {quant-ph},
  number = {8124}
}

@misc{Yankelevich:2026case,
  author       = {Yankelevich, Beatriz and Zhang, Eva and DeCaro, JonLuca and Grover, Jeffrey A. and Oliver, William D.},
  title        = {{Case Study: Agentic Calibration of Superconducting Qubits}},
  year         = {2026},
  howpublished = {\url{https://cdn.openai.com/pdf/case-study-agentic-calibration-of-superconducting-qubits.pdf}},
  note         = {Technical report, MIT and OpenAI, 4 September 2026}
}

@unpublished{Hou:2026strategy,
  author        = {Hou, Shi-Yao and Wu, Zipeng and Zhang, Chao and Feng, Guanru and Li, Keren and Xiang, Jingen},
  title         = {{Agent-assisted experimental strategy transfer across quantum processors}},
  year          = {2026},
  month         = {10},
  eprint        = {2610.21047},
  archivePrefix = {arXiv},
  primaryClass  = {quant-ph}
}

@article{Cao:2025kagents,
  author  = {Cao, Shuxiang and Zhang, Zijian and Alghadeer, Mohammed and Fasciati, Simone D. and Piscitelli, Michele and Bakr, Mustafa and Leek, Peter and Aspuru-Guzik, Al{\'a}n},
  title   = {{Automating quantum computing laboratory experiments with an agent-based AI framework}},
  journal = {Patterns},
  volume  = {6},
  number  = {10},
  pages   = {101372},
  year    = {2025},
  doi     = {10.1016/j.patter.2025.101372},
  eprint  = {2412.07978},
  archivePrefix = {arXiv},
  primaryClass  = {cs.AI}
}

@unpublished{Xu:2026vibe,
  author        = {Xu, Huikai and others},
  title         = {{Vibe Calibration: Autonomous Bring-up of a 112-Qubit Superconducting Quantum Processor by a Skill-Orchestrating Language Agent}},
  year          = {2026},
  eprint        = {2606.22376},
  archivePrefix = {arXiv},
  primaryClass  = {quant-ph}
}

@unpublished{Cao:2026qcaleval,
  author        = {Cao, Shuxiang and others},
  title         = {{QCalEval: Benchmarking Vision-Language Models for Quantum Calibration Plot Understanding}},
  year          = {2026},
  eprint        = {2604.25884},
  archivePrefix = {arXiv},
  primaryClass  = {quant-ph}
}

@misc{nvidia2026qcablueprint,
  author       = {{NVIDIA}},
  title        = {Quantum Calibration Agent Blueprint},
  year         = {2026},
  howpublished = {\url{https://github.com/NVIDIA/Quantum-Calibration-Agent-Blueprint}}
}

@misc{instrmcp,
  author       = {Cai, Jiaqi},
  title        = {{InstrMCP}: Instrumentation Control {MCP} Server},
  year         = {2026},
  howpublished = {\url{https://github.com/caidish/instrMCP}}
}

@inproceedings{Shiraishi:2026mcp,
  author    = {Shiraishi, Masaki and Hamamura, Ikko and Ishigaki, Tatsuya and Kadowaki, Tadashi},
  title     = {{A Model Context Protocol Server for Quantum Execution in Hybrid Quantum-HPC Environments}},
  booktitle = {2026 International Conference on Quantum Communications, Networking, and Computing (QCNC)},
  pages     = {1--6},
  year      = {2026},
  doi       = {10.1109/QCNC69040.2026.00145},
  eprint    = {2604.08318},
  archivePrefix = {arXiv},
  primaryClass  = {quant-ph}
}

@article{Negirneac:2021snz,
  author  = {Neg{\^\i}rneac, V. and Ali, H. and Muthusubramanian, N. and Battistel, F. and Sagastizabal, R. and Moreira, M. S. and Marques, J. F. and Vlothuizen, W. J. and Beekman, M. and Zachariadis, C. and Haider, N. and Bruno, A. and DiCarlo, L.},
  title   = {{High-Fidelity Controlled-$Z$ Gate with Maximal Intermediate Leakage Operating at the Speed Limit in a Superconducting Quantum Processor}},
  journal = {Phys. Rev. Lett.},
  volume  = {126},
  pages   = {220502},
  year    = {2021},
  doi     = {10.1103/PhysRevLett.126.220502},
  eprint  = {2008.07411},
  archivePrefix = {arXiv},
  primaryClass  = {quant-ph},
  number = {22}
}

@article{Rol:2020cryoscope,
  author  = {Rol, M. A. and Ciorciaro, L. and Malinowski, F. K. and Tarasinski, B. M. and Sagastizabal, R. E. and Bultink, C. C. and Salathe, Y. and Haandbaek, N. and Sedivy, J. and DiCarlo, L.},
  title   = {{Time-domain characterization and correction of on-chip distortion of control pulses in a quantum processor}},
  journal = {Appl. Phys. Lett.},
  volume  = {116},
  pages   = {054001},
  year    = {2020},
  doi     = {10.1063/1.5133894},
  eprint  = {1907.04818},
  archivePrefix = {arXiv},
  primaryClass  = {quant-ph},
  number = {5}
}

@inproceedings{Brown:2020fewshot,
  author        = {Brown, Tom B. and others},
  title         = {{Language Models are Few-Shot Learners}},
  booktitle     = {Advances in Neural Information Processing Systems},
  volume        = {33},
  pages         = {1877--1901},
  year          = {2020},
  eprint        = {2005.14165},
  archivePrefix = {arXiv},
  primaryClass  = {cs.CL}
}

@inproceedings{Yao:2023react,
    author = "Yao, Shunyu and Zhao, Jeffrey and Yu, Dian and Du, Nan and Shafran, Izhak and Narasimhan, Karthik and Cao, Yuan",
    title = "{ReAct: Synergizing Reasoning and Acting in Language Models}",
    booktitle = "{International Conference on Learning Representations (ICLR)}",
    year = "2023",
    eprint = "2210.03629",
    archivePrefix = "arXiv"
}

@inproceedings{Schick:2023toolformer,
    author = "Schick, Timo and Dwivedi-Yu, Jane and Dess{\`\i}, Roberto and Raileanu, Roberta and Lomeli, Maria and Hambro, Eric and Zettlemoyer, Luke and Cancedda, Nicola and Scialom, Thomas",
    title = "{Toolformer: Language Models Can Teach Themselves to Use Tools}",
    booktitle = "{Advances in Neural Information Processing Systems}",
    volume = "36",
    pages = "68539--68551",
    year = "2023",
    doi = "10.52202/075280-2997",
    eprint = "2302.04761",
    archivePrefix = "arXiv"
}

@unpublished{Esposito:2026wcv,
    author = "Esposito, Lorenzo and Papaluca, Andrea and Carrazza, Stefano",
    title = "{QiboAgent: a practitioner's guideline to open source assistants for Quantum Computing code development}",
    eprint = "2603.15538",
    archivePrefix = "arXiv",
    primaryClass = "quant-ph",
    month = "3",
    year = "2026"
}

@unpublished{Wang:2026cyt,
    author = "Wang, Duanyang and Qi, Lu and Xie, Yuanheng and Linke, Norbert M. and Brown, Kenneth R.",
    title = "{A hardware-safety-gated system for LLM-written native ARTIQ control code on a trapped-ion platform}",
    eprint = "2606.27231",
    archivePrefix = "arXiv",
    primaryClass = "quant-ph",
    month = "6",
    year = "2026"
}

@article{Alexeev:2024dqv,
    author = "Alexeev, Yuri and others",
    title = "{Artificial intelligence for quantum computing}",
    eprint = "2411.09131",
    archivePrefix = "arXiv",
    primaryClass = "quant-ph",
    doi = "10.1038/s41467-025-65836-3",
    journal = "Nature Commun.",
    volume = "16",
    number = "1",
    pages = "10829",
    year = "2025"
}

@unpublished{Gomez:2026hera,
    author = "Gomez, Zachary W. and Bittner, Nathan and McCourt, Jordan T. and Cao, Qingrui and Kalantre, Sandesh S. and Alexander, Benjamin H. and Zheng, Zhiren and Watanabe, Kenji and Taniguchi, Takashi and Sharpe, Aaron",
    title = "{HERA: Assessing an Autonomous Agent for Quantum Device Measurement}",
    eprint = "2610.39074",
    archivePrefix = "arXiv",
    month = "10",
    year = "2026",
    primaryClass = "cond-mat.mes-hall"
}

@unpublished{Tripathy:2026byg,
    author = "Tripathy, Animesh and Krishnan, Aswanth",
    title = "{Self-Specializing Vision-Language Transmon Chip Calibration in a Physics-Grounded Environment}",
    eprint = "2607.03193",
    archivePrefix = "arXiv",
    primaryClass = "quant-ph",
    month = "7",
    year = "2026"
}

@unpublished{Cai:2026instrmcp,
    author = "Cai, Jiaqi and others",
    title = "{Evaluating Instrument-Centered AI Agents for Table-Top Science Experiments}",
    eprint = "2610.41717",
    archivePrefix = "arXiv",
    month = "10",
    year = "2026",
    primaryClass = "cond-mat.mes-hall"
}

@article{Koch:2007hay,
    author = "Koch, Jens and Yu, Terri M. and Gambetta, Jay and Houck, A. A. and Schuster, D. I. and Majer, J. and Blais, Alexandre and Devoret, M. H. and Girvin, S. M. and Schoelkopf, R. J.",
    title = "{Charge-insensitive qubit design derived from the Cooper pair box}",
    eprint = "cond-mat/0703002",
    archivePrefix = "arXiv",
    doi = "10.1103/physreva.76.042319",
    journal = "Phys. Rev. A",
    volume = "76",
    number = "4",
    pages = "042319",
    year = "2007"
}

@article{Klimov:2018drift,
    author = "Klimov, P. V. and others",
    title = "{Fluctuations of Energy-Relaxation Times in Superconducting Qubits}",
    eprint = "1809.01043",
    archivePrefix = "arXiv",
    primaryClass = "quant-ph",
    doi = "10.1103/PhysRevLett.121.090502",
    journal = "Phys. Rev. Lett.",
    volume = "121",
    number = "9",
    pages = "090502",
    year = "2018"
}

@article{Muller:2019tls,
    author = "M{\"u}ller, Clemens and Cole, Jared H. and Lisenfeld, J{\"u}rgen",
    title = "{Towards understanding two-level-systems in amorphous solids: insights from quantum circuits}",
    eprint = "1705.01108",
    archivePrefix = "arXiv",
    primaryClass = "cond-mat.mes-hall",
    doi = "10.1088/1361-6633/ab3a7e",
    journal = "Rep. Prog. Phys.",
    volume = "82",
    number = "12",
    pages = "124501",
    year = "2019"
}

@article{Blais:2020wjs,
    author = "Blais, Alexandre and Grimsmo, Arne L. and Girvin, S. M. and Wallraff, Andreas",
    title = "{Circuit quantum electrodynamics}",
    eprint = "2005.12667",
    archivePrefix = "arXiv",
    primaryClass = "quant-ph",
    doi = "10.1103/RevModPhys.93.025005",
    journal = "Rev. Mod. Phys.",
    volume = "93",
    number = "2",
    pages = "025005",
    year = "2021"
}

@article{Sank:2016mit,
    author = "Sank, Daniel and others",
    title = "{Measurement-Induced State Transitions in a Superconducting Qubit: Beyond the Rotating Wave Approximation}",
    eprint = "1606.05721",
    archivePrefix = "arXiv",
    primaryClass = "quant-ph",
    doi = "10.1103/PhysRevLett.117.190503",
    journal = "Phys. Rev. Lett.",
    volume = "117",
    number = "19",
    pages = "190503",
    year = "2016"
}

@article{DiCarlo:2009alf,
    author = "DiCarlo, L. and Chow, J. M. and Gambetta, J. M. and Bishop, Lev S. and Johnson, B. R. and Schuster, D. I. and Majer, J. and Blais, A. and Frunzio, L. and Girvin, S. M. and Schoelkopf, R. J.",
    title = "{Demonstration of two-qubit algorithms with a superconducting quantum processor}",
    eprint = "0903.2030",
    archivePrefix = "arXiv",
    primaryClass = "cond-mat.mes-hall",
    doi = "10.1038/nature08121",
    journal = "Nature",
    volume = "460",
    number = "7252",
    pages = "240--244",
    year = "2009"
}

@article{Macklin:2015xkk,
    author = "Macklin, C. and O{\textquoteright}Brien, K. and Hover, D. and Schwartz, M. E. and Bolkhovsky, V. and Zhang, X. and Oliver, W. D. and Siddiqi, I.",
    title = "{A near{\textendash}quantum-limited Josephson traveling-wave parametric amplifier}",
    doi = "10.1126/science.aaa8525",
    journal = "Science",
    volume = "350",
    number = "6258",
    pages = "307--310",
    year = "2015"
}

@article{Knill:2007aqr,
    author = "Knill, E. and Leibfried, D. and Reichle, R. and Britton, J. and Blakestad, R. B. and Jost, J. D. and Langer, C. and Ozeri, R. and Seidelin, S. and Wineland, D. J.",
    title = "{Randomized benchmarking of quantum gates}",
    eprint = "0707.0963",
    archivePrefix = "arXiv",
    primaryClass = "quant-ph",
    doi = "10.1103/PhysRevA.77.012307",
    journal = "Phys. Rev. A",
    volume = "77",
    number = "1",
    pages = "012307",
    year = "2008"
}

@article{Magesan:2010tmc,
    author = "Magesan, Easwar and Gambetta, J. M. and Emerson, Joseph",
    title = "{Scalable and Robust Randomized Benchmarking of Quantum Processes}",
    eprint = "1009.3639",
    archivePrefix = "arXiv",
    primaryClass = "quant-ph",
    doi = "10.1103/PhysRevLett.106.180504",
    journal = "Phys. Rev. Lett.",
    volume = "106",
    number = "18",
    pages = "180504",
    year = "2011"
}

@article{Magesan:2012xfe,
    author = "Magesan, Easwar and others",
    title = "{Efficient Measurement of Quantum Gate Error by Interleaved Randomized Benchmarking}",
    eprint = "1203.4550",
    archivePrefix = "arXiv",
    primaryClass = "quant-ph",
    doi = "10.1103/PhysRevLett.109.080505",
    journal = "Phys. Rev. Lett.",
    volume = "109",
    number = "8",
    pages = "080505",
    year = "2012"
}

@article{Ouyang:2025nondet,
    author = "Ouyang, Shuyin and Zhang, Jie M. and Harman, Mark and Wang, Meng",
    title = "{An Empirical Study of the Non-Determinism of ChatGPT in Code Generation}",
    journal = "ACM Trans. Softw. Eng. Methodol.",
    volume = "34",
    number = "2",
    pages = "1--28",
    year = "2025",
    doi = "10.1145/3697010"
}

@inproceedings{Atil:2024nondet,
    author = "At{\i}l, Berk and others",
    title = "{Non-Determinism of ``Deterministic'' LLM System Settings in Hosted Environments}",
    booktitle = "{Proceedings of the 5th Workshop on Evaluation and Comparison of NLP Systems (Eval4NLP)}",
    pages = "135--148",
    year = "2025",
    doi = "10.18653/v1/2025.eval4nlp-1.12",
    eprint = "2408.04667",
    archivePrefix = "arXiv"
}

@inproceedings{Ruan:2024toolemu,
    author = "Ruan, Yangjun and Dong, Honghua and Wang, Andrew and Pitis, Silviu and Zhou, Yongchao and Ba, Jimmy and Dubois, Yann and Maddison, Chris J. and Hashimoto, Tatsunori",
    title = "{Identifying the Risks of LM Agents with an LM-Emulated Sandbox}",
    booktitle = "{International Conference on Learning Representations (ICLR)}",
    year = "2024",
    eprint = "2309.15817",
    archivePrefix = "arXiv"
}

@article{Wilkinson:2016fair,
    author = "Wilkinson, Mark D. and others",
    title = "{The FAIR Guiding Principles for scientific data management and stewardship}",
    journal = "Sci. Data",
    volume = "3",
    pages = "160018",
    year = "2016",
    doi = "10.1038/sdata.2016.18"
}

@unpublished{Dalyac:2026zlx,
    author = {Dalyac, Constantin and Dauphin, Alexandre and Henriet, Lo{\"\i}c and Jurczak, Christophe},
    title = "{Lowering the implementation barrier of neutral-atom quantum computing with agentic workflows}",
    eprint = "2607.25834",
    archivePrefix = "arXiv",
    primaryClass = "quant-ph",
    month = "7",
    year = "2026"
}

@unpublished{Fan:2026tte,
    author = "Fan, Zhiqiang and others",
    title = "{QMClaw: A Scalable General-purpose Framework for Quantum Measurement and Control}",
    eprint = "2609.04674",
    archivePrefix = "arXiv",
    primaryClass = "quant-ph",
    month = "9",
    year = "2026"
}

\end{document}